\documentclass[reprint,prl,aps,superscriptaddress]{revtex4-2}
\AtBeginDocument{\RenewCommandCopy\qty\SI}
\usepackage{times}
\usepackage{graphicx}
\usepackage{amsmath, braket, amsfonts}
\usepackage{amssymb}
\usepackage{sidecap}
\usepackage{bm, color, ulem}
\usepackage{xcolor}
\usepackage{ragged2e}
\usepackage{wrapfig,lipsum,booktabs}
\usepackage{lineno}
\usepackage{placeins}
\usepackage{tabularx}
\usepackage{makecell}
 
\usepackage{siunitx}

\newcommand{\be}{\begin{equation}}
\newcommand{\ee}{\end{equation}}
\newcommand{\kf}{$k_F$}

\usepackage{mathtools}
\usepackage{physics}

\DeclareUnicodeCharacter{03BD}{{$\nu$}}

\newcommand{\papertitle}{Electronic landscape beyond the layer polarized flat band in rhombohedral graphene}

\makeatletter
\def\maketitle{
\@author@finish
\title@column\titleblock@produce
\suppressfloats[t]}
\makeatother

\newcommand{\ef}{$E_F$}

\begin{document}

\title{\papertitle}

\def\SCI{Smalley-Curl Institute, Rice University, Houston, TX 77005, USA}
\def\RicePHYA{Department of Physics and Astronomy, Rice University, Houston, Texas 77005, USA}

\author{Shuting Peng}
\thanks{These authors contributed equally to this work.}
\affiliation{Department of Physics, University of California, Berkeley, California 94720, USA}
\affiliation{\RicePHYA}

\author{Yufei Du}
\thanks{These authors contributed equally to this work.}
\affiliation{\RicePHYA}

\author{Jiangxu Li}
\thanks{These authors contributed equally to this work.}
\affiliation{Department of Physics, The University of Texas at Dallas, Richardson, Texas 75080, USA}

\author{Yucheng Guo}
\thanks{These authors contributed equally to this work.}
\affiliation{\RicePHYA}

\author{Wenkai Zhao}
\affiliation{\RicePHYA}

\author{Zihan Wang}
\affiliation{\RicePHYA}

\author{Ningxu Zhu}
\affiliation{Applied Physics Graduate Program, Smalley-Curl Institute, Rice University, Houston, TX 77005, USA}

\author{Tieqiong Zhang}
\affiliation{Applied Physics Graduate Program, Smalley-Curl Institute, Rice University, Houston, TX 77005, USA}

\author{Yuxuan Yao}
\affiliation{\RicePHYA}

\author{Chris Jozwiak}
\affiliation{Advanced Light Source, Lawrence Berkeley National Laboratory, Berkeley, California 94720, USA}

\author{Aaron Bostwick}
\affiliation{Advanced Light Source, Lawrence Berkeley National Laboratory, Berkeley, California 94720, USA}

\author{Eli Rotenberg}
\affiliation{Advanced Light Source, Lawrence Berkeley National Laboratory, Berkeley, California 94720, USA}

\author{Ding Pei}
\affiliation{Synchrotron SOLEIL, L'Orme des Merisiers, Saint-Aubin, France}

\author{Pavel Dudin}
\affiliation{Synchrotron SOLEIL, L'Orme des Merisiers, Saint-Aubin, France}

\author{Jos\'e Avila}
\affiliation{Synchrotron SOLEIL, L'Orme des Merisiers, Saint-Aubin, France}

\author{Kenji Watanabe}
\affiliation{Research Center for Electronic and Optical Materials, National Institute for Materials Science, Tsukuba, Japan}

\author{Takashi Taniguchi}
\affiliation{Research Center for Materials Nanoarchitectonics, National Institute for Materials Science, Tsukuba, Japan}

\author{Junichiro Kono}
\affiliation{\RicePHYA}
\affiliation{Department of Electrical and Computer Engineering, Rice University, Houston, TX 77005, USA}
\affiliation{Department of Materials Science and NanoEngineering, Rice University, Houston, TX 77005, USA}
\affiliation{\SCI}

\author{Fan Zhang}
\thanks{These authors are co-corresponding authors: zhang@utdallas.edu,  robertjb@berkeley.edu, yx71@rice.edu, and my32@rice.edu.}
\affiliation{Department of Physics, The University of Texas at Dallas, Richardson, Texas 75080, USA}

\author{Robert J. Birgeneau}
\thanks{These authors are co-corresponding authors: zhang@utdallas.edu,  robertjb@berkeley.edu, yx71@rice.edu, and my32@rice.edu.}
\affiliation{Department of Physics, University of California, Berkeley, California 94720, USA}

\author{Yonglong Xie}
\thanks{These authors are co-corresponding authors: zhang@utdallas.edu,  robertjb@berkeley.edu, yx71@rice.edu, and my32@rice.edu.}
\affiliation{\RicePHYA}
\affiliation{\SCI}
\affiliation{Rice Advanced Materials Institute, Rice University, Houston, TX 77005, USA}

\author{Ming Yi}
\thanks{These authors are co-corresponding authors: zhang@utdallas.edu,  robertjb@berkeley.edu, yx71@rice.edu, and my32@rice.edu.}
\affiliation{\RicePHYA}
\affiliation{\SCI}
\affiliation{Rice Advanced Materials Institute, Rice University, Houston, TX 77005, USA}
\affiliation{Rice Laboratory for Emergent Magnetic Materials, Rice University, Houston, Texas 77005, USA}

\maketitle

\textbf{Rhombohedral graphene~\cite{castro2009electronic,Koshino2009TrigonalWarping,Zhang2010ABCTrilayerBands} hosts a remarkable variety of correlated and topological phases, including fractional quantum anomalous Hall states, chiral superconductivity, and more recently, metallic Wigner crystals. The emergence of metallic Wigner crystals with hole-like transport despite electron doping, in close proximity to chiral superconductivity~\cite{Han2026Evidence,zhou2026competing}, has raised fundamental questions about the underlying electronic structure of these competing phases. Recent theories have identified a W-shaped conduction band as a favorable ingredient for unconventional electron crystallization, while its distinct Fermiology may have broader implications for superconductivity and fractional topological states~\cite{Dong2026CrystalsCaughtDoping,Kim2026HoleSelfDoping,Abouelkomsan2026ManyCrystals,Zheng2026LifshitzSC,Desrochers2026FractionalAHCrystals}. However, direct spectroscopic evidence for this dispersion remains elusive. Here, we use nano-focused angle-resolved photoemission spectroscopy combined with in situ surface doping to map the displacement-field-dependent band dispersion of rhombohedral heptalayer graphene. We resolve a W-shaped conduction-band concomitant with suppressed spectral weight near the Fermi level, signaling that electronic correlations are at work. At stronger displacement fields, we uncover a distinct layer-hybridized regime in which the original flat bands reconstruct into a manifold of three nearly dispersionless bands, with rich quantum-geometric textures predicted by model calculations. Our results establish the electronic structure essential to understanding competing phases in rhombohedral graphene and reveal a new multiband regime for exploring correlated and topological states.}

Rhombohedral multilayer graphene (RMG) hosts a pair of flat conduction and valence bands~\cite{castro2009electronic,Koshino2009TrigonalWarping,Zhang2010ABCTrilayerBands}
whose wavefunctions are predominantly localized on the two outermost layers. In a stack of N layers, these bands exhibit an approximately $E\propto k^N$ dispersion, where E and k are the energy and momentum respectively. An out-of-plane displacement field breaks inversion symmetry, opens a gap at the charge-neutrality point (CNP), yielding narrow, layer-polarized bands conventionally described by a U-shaped dispersion with a minimum at the valley center. This approximated band picture has provided a widely used starting point for microscopic theories of correlated and topological phases, including fractional quantum anomalous Hall states, chiral superconductivity, and various symmetry-broken states. The surface-derived electronic structure and its response to electrostatic gating have also been investigated by photoemission spectroscopy~\cite{Ohta2006Controlling,ohta2007interlayer,coletti2013revealing,bao2017stacking, gao2020large,pierucci2015evidence,wang2018flat,henck2018flat,Zhang2024CorrelatedTopologicalFlatBands,Zhang2026MoireEnhancedFlatBand}.

Recent discoveries of metallic Wigner crystals adjacent to chiral superconductivity have highlighted the importance of going beyond the conventional U-shaped band approximation to understand the competing correlated phases at high displacement fields~\cite{Han2026Evidence,zhou2026competing}.
In particular, a W-shaped conduction band with finite-momentum minima has been proposed as a key ingredient in explaining the anomalous hole-like transport observed in electron-doped metallic Wigner crystals~\cite{Han2026Evidence,Dong2026CrystalsCaughtDoping,Kim2026HoleSelfDoping,Abouelkomsan2026ManyCrystals}.
Although not yet directly resolved spectroscopically, such a dispersion can support an annular Fermi surface, altering the normal-state Fermiology relevant for superconductivity~\cite{Zheng2026LifshitzSC,Kalantre2026Fermiology}, while its finite-momentum minima can also influence the energetics of fractional anomalous Hall states and competing phases~\cite{Desrochers2026FractionalAHCrystals}.
In this work, using nano-focused angle-resolved photoemission spectroscopy (nano-ARPES) and \textit{in situ} surface doping, we provide spectroscopic evidence for the W-shaped conduction band in rhombohedral heptalayer graphene (R7G) and uncover a new multi-flat-band regime at stronger displacement fields (Fig. 1a).

% Recent studies of RMG encapsulated by hexagonal boron nitride (hBN) have mapped an increasingly rich displacement-field-tuned phase diagram ~\cite{Han2025signatures,dutta2026reconfigurable,sheekey2026visualizing,hua2026multi,yoon2026majorana,Han2026Evidence,zhou2026competing,Li2026TransdimensionalAHE}. These phenomena have so far been understood within the conventional layer-polarized regime, where the low-energy physics is described by a single pair of surface-derived flat bands. Recent angle-resolved photoemission spectroscopy (ARPES) measurements with a single back-gate device geometry has allowed the confirmation of such surface flat bands under displacement field tuning~\cite{Zhang2026fieldinduced}. However, recently, numerous transport and scanning tunneling microscopy studies have reported the observation of Wigner crystal phases, the origin of which requires going beyond displace-field flattened bands in the layer-polarized regime~~\cite{Sun2026ElectronCrystals}. At the limit of the displacement field achieved in conventional back-gating measurements, the low energy bands still exhibit flat bands, incompatible with the theoretical prediction of electronic structures inducive to Wigner crystal states.

 \begin{figure*}[ht!]
    \centering
    \includegraphics[width=\textwidth]
    {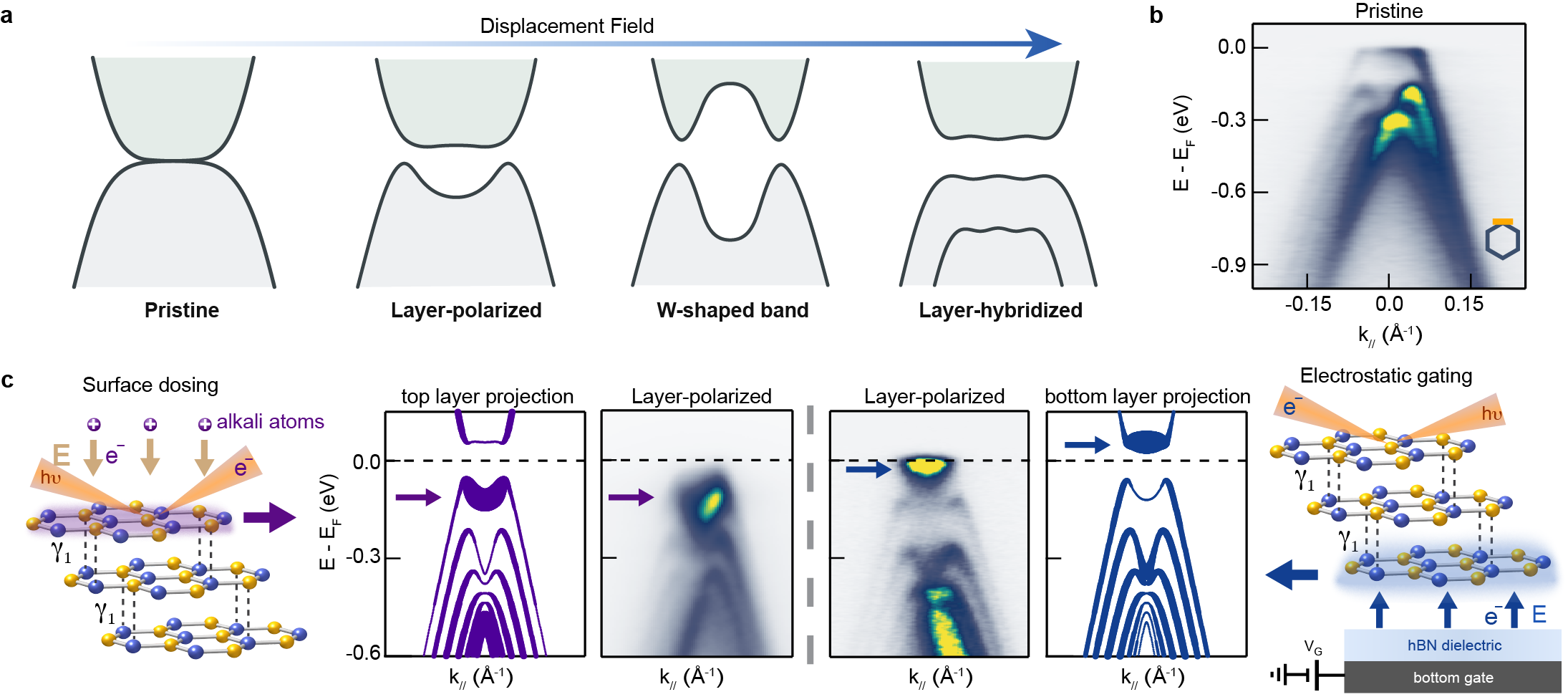}
    \caption{\textbf{Displacement-field tuning of low-energy bands in rhombohedral heptalayer graphene.} 
    \textbf{a}, Schematic evolution of the low-energy bands, showing, from left to right, the pristine flat band at zero displacement field ((D=0)), the low-field regime, the W-shaped band regime, and the flat-band manifold regime. The arrow indicates increasing displacement field.
    \textbf{b}, Spectral image of pristine R7G along the momentum cut at the K point showing the flat valence-band near the Fermi level. Inset: the
    location of the momentum cut.
    \textbf{c}, Comparison between surface dosing (left) and electrostatic back gating (right). In surface dosing, ionized alkali-metal atoms on the exposed graphene surface provide electron doping and generate an effective displacement field from the top surface, whereas electrostatic gating applies the field from the bottom graphite gate through the hBN dielectric. Because nano-ARPES predominantly probes the topmost graphene layers, the two geometries produce complementary layer-selective spectral weight. The central panels compare representative finite-field spectra with the corresponding layer-projected calculations, illustrating the enhanced valence-band spectral weight for surface dosing and enhanced conduction-band spectral weight for back gating. $\gamma_1$ denotes the vertical nearest-neighbor interlayer hopping between adjacent graphene layers.
}
    \label{fig1}
 \end{figure*}

\vspace{-10pt}
\section*{Pristine and layer-Polarized surface flat band in R7G}
\vspace{-8pt}
To enable %in situ surface dosing and back-gating under 
nano-ARPES measurements of R7G, we fabricate ultra-high quality devices with large, exposed graphene regions using the recently developed hexagonal boron nitride (hBN) sliding technique (see Methods)~\cite{Pack2025sliding}. Optical images of the devices are shown in Extended Data Fig. 1. Exposed R7G and Bernal-stacked heptalayer graphene (B7G) rest on hBN above a graphite gate, and are grounded through a common graphite contact to avoid charging during photoemission. %We stress that, 
As both graphene regions undergo identical dosing, B7G, which remains gapless throughout~\cite{Bao2011StackingTransport,zou2013transport,shi2020electronic}, provides an important control against extrinsic effects unrelated to the displacement field. 

In the pristine state of R7G, an extremely flat band is observed near \ef~at the K point (Fig.~\ref{fig1}b) (see Extended Data Fig. 2). The electronic structure is relatively isotropic around the K point except for a weak trigonal warping effect, as revealed by additional cuts shown in Extended Data Fig. 3. To apply a displacement field, we employ two approaches (Fig.~\ref{fig1}c): back-gating through hBN dielectric, and in situ alkali-metal surface dosing. While back-gating is an well-established method of electrostatic control in two-dimensional materials, surface dosing is often used in ARPES to electron-dope samples and access otherwise unoccupied electronic states. In RMG, charge transfer from alkali-metal adatoms leaves positive ions at the top graphene surface. Surface dosing therefore acts as an effective top gate, simultaneously tuning both carrier density and displacement field. The experimental spectra obtained using these two approaches and the corresponding layer-projected calculations at low displacement fields (Fig. 1c) are consistent with previously established layer-polarized regime featuring a U-shaped conduction band. These results also highlight the complementary information provided by the two geometries, owing to the surface sensitivity of photoemission: surface dosing reveals the flat valence-band and dispersive conduction-band portions, whereas back-gating highlights the flat conduction-band and dispersive valence-band portions. Moreover, by transferring charge directly to the top graphene surface without an intervening gate dielectric, surface dosing enables much larger effective displacement fields beyond the dielectric breakdown limit of conventional electrostatic gating (Extended Data Figs. 4 and 5). To compare the strength of displacement field between the two methods, we develop a methodology to extract an effective displacement field from the surface dosing by benchmarking the measured dispersions against calculations under known displacement field strength (see Methods and Extended Data Fig. 5).
In the following, we focus on surface-dosing measurements to explore the evolution of the band dispersion at stronger displacement fields.

\vspace{-10pt}
 \section*{W-shaped Band and Spectral Weight Suppression}
 \vspace{-8pt}
\begin{figure*}[ht!]
    \centering
    \includegraphics[width=\textwidth]{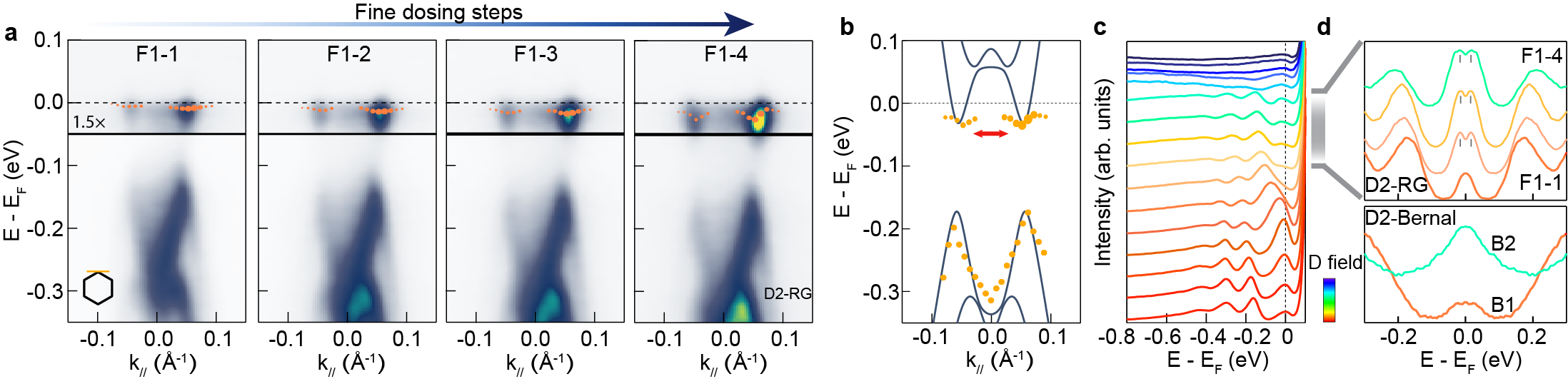}
    \caption{
    \textbf{W-Shaped band and spectral weight suppression}
    \textbf{a}, ARPES spectra measured at four representative fine dosing steps (F1-1--F1-4).
    The upper panels show the near-$E_{\mathrm{F}}$ region with the intensity enhanced by a factor of 1.5 to highlight the weak spectral features.
    Orange markers indicate the extracted band positions.
    \textbf{b}, Comparison between the experimentally extracted band positions (orange markers) and the calculated band structure (blue curves) at the corresponding displacement field.
    \textbf{c}, Evolution of the EDCs at \kf~after removal of the Fermi--Dirac distribution with increasing surface dosing, starting from the pristine state (red).
    The color scale represents the estimated displacement field calibrated from the charge neutrality point shift of R7G (see Method).
    The gray shaded region marks the energy window where spectral weight is suppressed near $E_{\mathrm{F}}$.
    \textbf{d}, High-energy-resolution symmetrized EDCs measured in the R7G region (top) and the Bernal-stacked graphene region of the same device (bottom).
    The R7G spectra show a suppression of spectral weight within the same gray-shaded energy window identified in \textbf{c}, whereas no corresponding suppression is observed in Bernal-stacked graphene.
    }
    \label{fig2}
\end{figure*}

Figure~\ref{fig2}a shows the evolution of the conduction band with increasing surface dosing beyond the layer-polarized regime. As the conduction band crosses below \ef, the spectral intensity becomes concentrated at finite momenta on either side of K, rather than at the valley center. These features are consistent with a Mexican-hat or W-shaped conduction band, in sharp contrast to the conventional U-shaped conduction band reported in previous spectroscopic studies~\cite{Zhang2026fieldinduced}. Comparison between the experimentally extracted band positions and calculated dispersions (Fig. 2b) further supports this identification, although the measured band curvature appears smaller than predicted. To examine this discrepancy, we analyze the Fermi--Dirac-divided energy distribution curves (EDCs) at $k_F$ as a function of dosing (Fig.~\ref{fig2}c). Starting from the pristine state (red), the flat-band peakshifts below \ef~due to the added carriers via dosing, while  the lowest conduction band at \ef. As this conduction band becomes occupied, its spectral peak remains below \ef,
revealing a suppression of spectral weight near \ef~over a finite intermediate dosing range before a recovery at higher dosing. This behavior is reproduced in independent high-energy-resolution measurements: the symmetrized R7G spectra exhibit a pronounced suppression near \ef, whereas no corresponding feature is observed in the nearby Bernal-stacked heptalayer graphene (B7G) region on the same device subjected to the same dosing and grounding conditions (Fig.~\ref{fig2}d) (Extended Data Fig. 6). The absence of such a feature in the single-particle calculations therefore points to many-body correlations as a possible origin of the observed spectral-weight suppression.

These observations are particularly relevant to recent theories of metallic Wigner crystallization in rhombohedral graphene~\cite{Dong2026CrystalsCaughtDoping,Kim2026HoleSelfDoping,Abouelkomsan2026ManyCrystals,deng2026metallic}, which identify the W-shaped conduction band as a key ingredient for unconventional electron crystallization and anomalous hole-like transport. Our measurements provide direct spectroscopic support for this proposed band structure, while the accompanying spectral-weight suppression suggests that many-body correlations may already be important when the band is lightly doped, even at approximately 17 K, well above the sub-kelvin temperatures at which metallic Wigner crystallization has been observed~\cite{Han2026Evidence,zhou2026competing}. Together, these findings provide experimental insight into the electronic structure and possible correlation effects relevant to Wigner crystallization and its neighboring correlated phases.

\vspace{-8pt}
\section*{Layer-hybridized flat band manifold}
\vspace{-8pt}
 \begin{figure*}
      \centering
      \includegraphics[width=\textwidth]{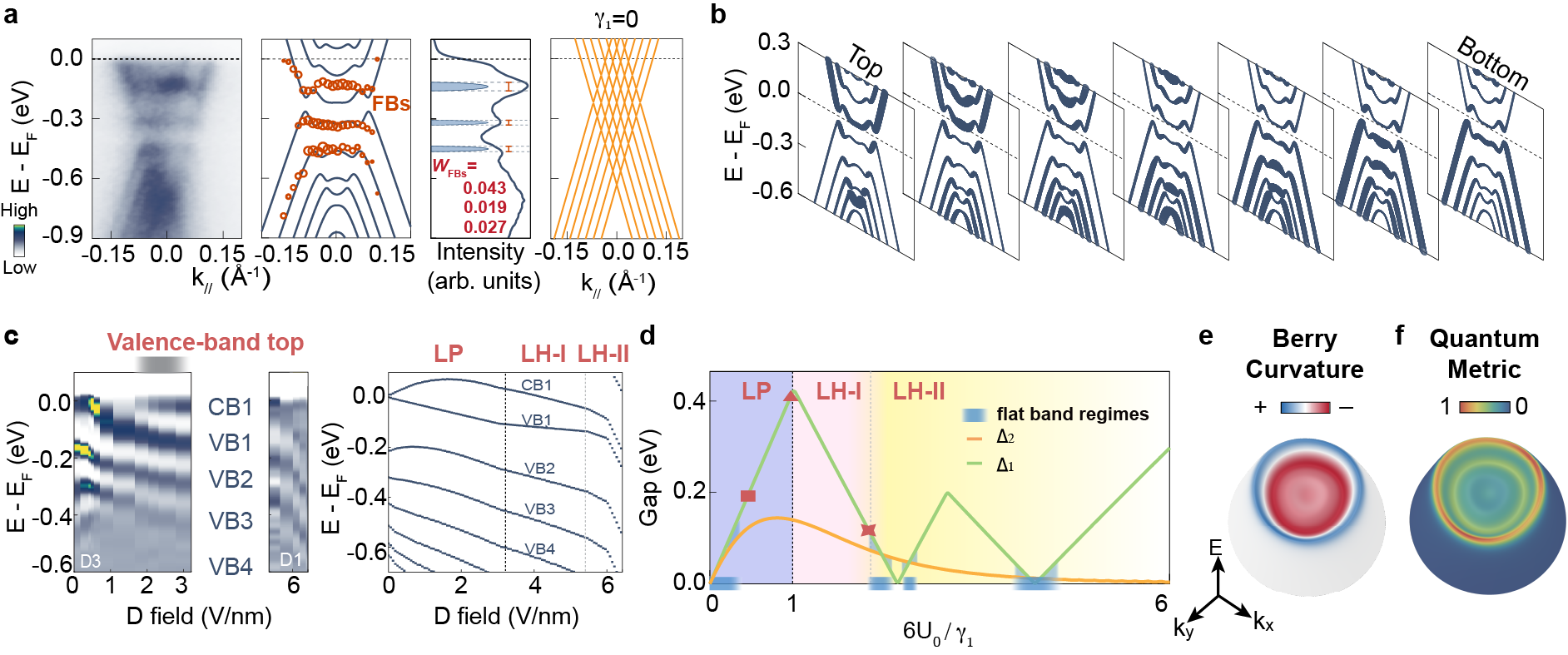}
    \caption{\textbf{Displacement-field-driven flat-band manifold and quantum-geometry ripples.}
   \textbf{a}, Measured and calculated band dispersions in the layer-hybridized-II (LH-II) regime. From left to right: nano-ARPES spectrum; calculated dispersion overlaid with experimentally extracted band positions (orange circles); energy distribution curve showing three flat-band peaks with estimated bandwidths of 43, 19, and 27~meV; and calculated dispersion with $\gamma_1=0$, showing the crucial role of interlayer hopping in forming the flat-band manifold.
    \textbf{b}, Calculated layer-projected band structures in the LH-II regime, ordered from the top to the bottom graphene layer, showing substantial flat-band spectral weight distributed across multiple layers.
    \textbf{c}, Evolution of the band extrema with increasing displacement field. The left panels show the experimental second-derivative spectra plotted against the estimated displacement field, and the right panel shows the corresponding calculated evolution of the K-point band energies, reproducing the experimentally observed reconstruction. CB1 and VB1--VB4 label the conduction- and valence-band branches, respectively. The dashed lines separate the layer-polarized (LP), layer-hybridized-I (LH-I), and LH-II regimes.
    \textbf{d}, Calculated evolution of the direct gap at K, $\Delta_1$, and the gap at the finite-momentum band edge, $\Delta_2$, as a function of $6U_0/\gamma_1$, where $U_0$ is the potential-energy difference between adjacent graphene layers. The shaded regions indicate the LP, LH-I, and LH-II regimes. The square, triangle, and star mark representative model parameters. Blue shaded regions indicate where flat bands are expected in our model when $\Delta_1$ and $\Delta_2$ are comparable.
    \textbf{e}--\textbf{f}, Berry curvature and quantum metric in the LH-II regime. The topmost valence band is shown in a 3D perspective view, where the Berry curvature (\textbf{e}) or quantum metric (\textbf{f}) is normalized by its maximum absolute value and encoded by the color.
}
      \label{fig3}
 \end{figure*}

Upon further surface dosing beyond the W-shaped conduction-band regime, we observe a new manifold of three nearly flat bands (Fig.~3a), with estimated bandwidths of approximately 43, 19, and 27 meV. These features are qualitatively reproduced by the calculated band structure (Fig.~3b).
The microscopic origin of this reconstruction can be understood from the interplay between interlayer hopping $\gamma_1$ and the field-induced potential difference $U_0$ between adjacent graphene layers. We illustrate this by considering a simple continuum model (see Methods) where artificially setting $\gamma_1$ to zero eliminates the avoided crossings and the resulting flat-band manifold (Fig.~3a). This evolution can be understood as the following: at relatively low displacement fields, the surface-derived bands remain energetically separated from the interior dimer-derived states. As the field increases, the latter enter the low-energy window and hybridize with the surface-derived bands. 

%which also captures the experimentally observed evolution of the valence-band branches with increasing displacement field (Fig.~3c). 
%The importance of interlayer coupling is illustrated by artificially setting the nearest-neighbor interlayer hopping $\gamma_1$ to zero, which eliminates the avoided crossings and the resulting flat-band manifold (Fig.~3a). 

We illustrate this progression with calculation at three representative displacement fields, spanning the layer-polarized regime, an intermediate layer-hybridized regime, and the high-field flat-band manifold (Extended Data Fig.~7). The resulting avoided crossings redistribute the layer character among different branches and produce locally flattened dispersions, particularly when the hybridizing bands have opposite group velocities. Successive avoided crossings eventually generate the flat-band manifold. 
For this state in particular, layer-projected calculations confirm that the three flat bands have substantial spectral weight distributed across multiple graphene layers (Fig.~3b), in contrast to the predominantly surface-localized bands of the conventional layer-polarized regime. These results identify a new layer-hybridized flat-band regime that emerge only at strong displacement fields.
This evolution tuned by displacement field can also be visualized by the experimentally observed evolution of the valence-band branches with increasing displacement field and its agreement with calculations (Fig.~3c). The condition for identifying flat bands over this evolution can be quantified by comparing the direct gap at K ($\Delta_1$) with the gap at the finite-momentum band edge ($\Delta_2$). As the displacement field increases, the two gaps first diverge and then become comparable again, capturing the loss and reemergence of band flatness (Fig.~3d). The high-field flat bands therefore arise from a different microscopic mechanism than the conventional surface-derived flat bands.

The layer hybridization also produces nested quantum-geometric textures arising from successive avoided crossings (Fig.~3e,f). For one spin and valley, the layer-polarized regime~\cite{Zhang2011SpontaneousQH,bernevig2025berry} provides the familiar reference: the Berry curvature and quantum metric are concentrated on a single ring at the finite-momentum band edge (Extended Data Fig. 7c, 7d). 
%Whereas the band is relatively flat inside the ring, the velocity increases steeply outside it. 
%% ref1 is PRL 106, 156801 (2011); ref 2 is arXiv:2503.09692 (2025). 
In the layer-hybridized regimes, each successive surface–dimer anticrossings produces an additional concentric feature in the Berry curvature and quantum metric (Extended Data Fig. 7g,h). These rings occur
%The trace of the quantum metric is always positive, and each new ring corresponds to a new anticrossing, 
where the interband separation is smallest and the layer composition of the wavefunctions changes most rapidly with momentum. 
%The trace of the quantum metric is nonnegative, whereas the Berry-curvature rings can alternate in sign. 
These resulting nested ripples, to our knowledge, have not been reported elsewhere.
%and provide a quantum-geometric fingerprint of the same sequence of layer-character exchanges that builds the flat-band manifold. 
%These strongly structured quantum-geometric properties, 
Together with the emergence of multiple flat bands, they offer a new setting for exploring correlated and topological phases in rhombohedral graphene~\cite{Lu2024Fractional,bernevig2025berry}.

\vspace{-12pt}
\section*{Discussion}
\vspace{-8pt}
Our results establish the electronic landscape of rhombohedral graphene beyond the layer-polarized, U-shaped band picture that underlies most theories of its correlated and topological phases. 
We reveal two distinct departures from this picture that elicit further theoretical and experimental investigations. The W-shaped conduction band that we resolve provides a missing spectroscopic link to the recently proposed mechanisms of metallic Wigner crystallization. The spectral-weight suppression at \ef~when the W-shaped conduction band is lightly doped raises questions about its microscopic origin and possible connection to the correlated phases emerging at much lower temperatures. The newly discovered layer-hybridized flat-band manifold provides a new platform for realizing fractional topological states when combined with moiré superlattices. More broadly, our work uncovers a new mechanism for generating multiple flat bands, that may extend to other layered material in which the achievable potential drop and the interlayer coupling are comparable.

\bibliographystyle{apsrev4-1}
\bibliography{references}

% Acknowledgements
\section*{Acknowledgments} 
We thank Matthew Yankowitz, Ellis Thompson and Toby Chu for sharing the recipe for the BN sliding technique, and Qimiao Si for helpful discussions.
S.P., R.J.B. and work at Berkeley was supported by NSF under grant Nos. DMR-2324034 and DMR-2324035. 
The nano-ARPES work at Rice was supported by the U.S. Department of Energy, BES grant No. DE-SC0026179 (Y.G.), the Gordon and Betty Moore Foundation’s EPiQS Initiative through grant No. GBMF9470 and the Robert A. Welch Foundation Grant No. C-2175 (M.Y.). 
Y.X. was primarily supported by Robert A. Welch Foundation Grant No. C-2219 (device fabrication) and the NSF CAREER DMR-2339623 (manuscript writing). Y.X. acknowledges additional support from a David and Lucile Packard Fellowship for Science and Engineering and the Scialog grant \#SA-QMI-2025-081a from Research Corporation for Science Advancement and The Brinson Foundation. Y.Y. acknowledges support from the Nettie S. Autrey Fellowship.
Work at UCB and LBL was funded by the U.S. DOE, BES under Contract No. DE-AC02-05CH11231 (Quantum Materials Program KC2202). 
This research used resources of the Advanced Light Source, a U.S. Department Of Energy (DOE) Office of Science User Facilities under contract Nos. DE-AC02-05CH11231. K.W. and T.T. acknowledge support from the CREST (JPMJCR24A5), JST and World Premier International Research Center Initiative (WPI), MEXT, Japan. 
Conceptual work performed at UTD was supported by the Department of Energy under grant number DOE DE-SC0026583 (F.Z.). Materials computation performed at UTD was supported by the Welch Foundation under Grant No. AT-2264-20250403 (J.L.) and by NSF under Grants No. DMR-2414726 (F.Z.) and No. DMR-2324033 (J.L.).

\section*{Author contributions}
M.Y., Y.X., F.Z., and R.J.B. supervised the project.
S.P., Y.G., Y.D., N.Z., and T.Z. performed the ARPES measurements and data analysis with help from C.J., A.B., E.R., D.P., P.D., and J.A., under the guidance of M.Y., R.J.B. and J.K.
Y.D., W.Z., Y.Y. and Z.W. fabricated the devices under the guidance of Y.X., J.L. carried out the tight-binding calculations, developed the analytical model, and performed the theoretical analysis under the guidance of F.Z. K.W. and T.T. synthesized the hBN crystals. All authors discussed the results and contributed to the writing of the manuscript.

\section*{Competing interests}
The authors declare no competing interests.

\section*{Data availability}
All supporting data for this paper and other findings of this study are available from the corresponding authors upon request. 

\section*{Code availability}
All numerical codes for this paper and other findings of this study are available from the corresponding authors upon request. 

% Methods

\section*{Methods}

\subsection{Sample fabrication}
Hexagonal boron nitride (hBN), rhombohedral heptalayer graphene (R7G), and graphite flakes were mechanically exfoliated from bulk crystals onto SiO$_2$/Si substrates. Rhombohedral domains were first identified by infrared imaging~\cite{Lu2025Nature} and subsequently confirmed by Raman microscopy (Extended Data Fig.~\ref{fig:S1devices}). The selected rhombohedral domains were then isolated by atomic force microscopy (AFM) anodic oxidation to prevent relaxation of the stacking order during subsequent fabrication steps~\cite{li2018electrode}.

The open-surface heterostructures of R7G and B7G were fabricated using a dry-transfer process ~\cite{Wang2013Science} combined with the hBN sliding technique~\cite{Pack2025sliding}. A polypropylene carbonate film was used to sequentially pick up the top hBN, multilayer graphite, R7G, bottom hBN, and bottom graphite gate, followed by transfer onto a SiO$_2$/Si chip with pre-patterned Au electrodes. To avoid the formation of a large moiré superlattice, the long, straight edges of the R7G and bottom hBN flakes were intentionally misaligned during assembly. After assembling the heterostructure, the top hBN layer was slid away using a customized PDMS stamp, leaving the graphene surface exposed for \textit{in situ} alkali-metal dosing and ARPES measurements.

\subsection{nano-ARPES measurements}
Surface-dosing nano-ARPES measurements were performed at Beamline 7.0.2 (MAESTRO) of the Advanced Light Source. Before the measurements, the samples were annealed \textit{in situ} under ultrahigh-vacuum conditions at $150\,^{\circ}\mathrm{C}$ for more than 6 hours. The base pressure during the measurements was better than $3.5\times10^{-11}$~torr. The measurements were performed at a sample temperature of 16.7~K using incident photons with an energy of 75~eV. Linearly horizontally polarized light was used for all measurements.

Photoelectrons were collected using an R4000 electron analyzer equipped with electrostatic deflectors. The incident photon beam was focused to a spot size of approximately 2~$\mu$m.
The data presented in Figs.~1, 3 were acquired using an analyzer pass energy of 50~eV and a slit width of 0.3~mm, yielding total energy and angular resolutions of approximately 40~meV and $0.1^{\circ}$, respectively. The data presented in Fig.~2 were acquired using an analyzer pass energy of 20~eV and a slit width of 0.2~mm, yielding total energy and angular resolutions of approximately 15~meV and $0.1^{\circ}$, respectively.

Spatially resolved photoemission intensity maps were first acquired to locate the rhombohedral heptalayer graphene regions and the neighboring Bernal-stacked graphene regions. The rhombohedral and Bernal-stacked regions of the same device were measured under the same dosing conditions and share a common electrical ground. Crucially, the Bernal-stacked region was used as a reference to distinguish the field-driven gap evolution in rhombohedral graphene from possible charging effects, Fermi-level drift, or changes in the experimental resolution.

Alkali metals of either potassium (K) or rubidium (Rb) were deposited \textit{in situ} onto the exposed graphene surface using a commercial alkali-metal dispenser operated at a current of approximately 5.6--5.8~A. Each deposition step lasted approximately 30~s and was followed by ARPES measurements without changing the sample position or measurement geometry.

Gating-dependent nano-ARPES measurements were performed at the ANTARES beamline of Synchrotron SOLEIL in France at a sample temperature of 84 K, using a photon energy of 75 eV and an overall energy resolution of 40 meV.

Data shown in the figures were obtained from four devices as shown and labeled in Extended Data Fig.1: Fig. 1b (D4), 1c (D1),  Fig. 2 (D2), Fig. 3(D1, D3), Extended Data Fig. 2 (D1 and D4), Extended Data Fig. 3 (D3), Extended Data Fig. 4 (D1), Extended Data Fig. 6 (D4), Extended Data Fig. 7 (D3).

\subsection{Estimation of the dosing-induced displacement field}\label{sec:S3}
As discussed in the main text, surface dosing can generate much larger displacement fields compared to the limitation of back-gating. Here, we describe the procedure for estimating the effective displacement field using the combination of the measured ARPES spectra and model calculations in a two-step process. First, to place the gating and surface-dosing measurements on a common displacement field scale, we calibrate the calculated band evolution using the gating experiment, for which the applied displacement field by the back gate is known. Specifically, we match the characteristic changes in the calculated low-energy band structure to those in the gating data (Extended Data Fig. 5b, 5c). This allows us to convert the calculated interlayer potential difference $U_0$ to the experimentally applied displacement fields. Second, we match the same characteristics in the band structure in the surface-dosing data to calibrated calculation to identify the corresponding interlayer potential difference $U_0$ and hence the effective displacement field. Each dosing condition can therefore be assigned an effective displacement field allowing us to place the calculations, gating and dosing data on an absolute displacement-field scale (Extended Data Fig. 5a).

\subsection{DFT calculations and tight-binding parametrization}
\label{sec:SI_DFT_TB}

The zero-field electronic band structure of R7G was calculated using the Vienna \textit{Ab initio} Simulation Package (VASP). The exchange--correlation energy was treated within the Perdew--Burke--Ernzerhof generalized-gradient approximation. Van der Waals interactions were included using the Grimme DFT-D2 correction. A plane-wave energy cutoff of $600$~eV and a $21\times21\times1$ $\mathbf{k}$-point mesh were used. A vacuum spacing of $20$~\AA{} was introduced along the out-of-plane direction to avoid interactions between periodic images. The final structure had an adjacent-layer spacing of $3.35$~\AA. The electronic self-consistency threshold was set to $10^{-7}$~eV, and the atomic positions were relaxed until the residual force on each atom was smaller than $10^{-4}$~eV/\AA. The spin--orbit coupling is negligibly weak and thus was not considered.

The low-energy zero-field DFT bands near the K and K$'$ valleys were fitted using a fourteen-orbital $\pi$-band tight-binding model with one carbon $p_z$ orbital on each sublattice site,
\begin{equation}
    \left(
    A_1,B_1,A_2,B_2,\ldots,A_7,B_7
    \right).
\end{equation}
The hopping parameters used in the model are
\begin{equation}
\begin{split}
    \gamma_0 &= 2.7048~\mathrm{eV},\\
    \gamma_1 &= 0.3888~\mathrm{eV},\\
    \gamma_2 &= -0.0070~\mathrm{eV},\\
    \gamma_{3,4} &= 0.1611~\mathrm{eV}.
\end{split}
\label{eq:SI_TB_parameters}
\end{equation}
Here, $\gamma_0$ is the nearest-neighbor intralayer hopping responsible for the Dirac velocity; 
$\gamma_1$ is the vertical nearest-neighbor interlayer hopping splitting the low- and high-energy bands; 
$\gamma_2$ is the vertical next-nearest-neighbor interlayer hopping partially responsible for trigonal warping; 
$\gamma_{3}$ is the effective skew-interlayer hopping partially responsible for trigonal warping.
$\gamma_{4}$ is the effective skew-interlayer hopping responsible for particle-hole asymmetry. In the real-space neighbor-shell implementation, $\gamma_0$, $\gamma_1$, and $\gamma_2$ correspond to shells 2, 5, and 21, respectively.

The displacement field-dependent band structures were subsequently calculated using the DFT-parametrized tight-binding model. The hopping parameters were kept fixed, and the out-of-plane displacement field was introduced through a layer-dependent onsite potential,
\begin{equation}
    H_{\mathrm{TB}}(U_0)
    =
    H_{\mathrm{TB}}^{(0)}
    +
    \sum_{l=1}^{7}
    \sum_{\alpha=A_l,B_l}
    U_l\,
    c_{\alpha}^{\dagger}c_{\alpha},
\label{eq:SI_field_TB}
\end{equation}
where
\begin{equation}
    U_l=(l-4)U_0.
\label{eq:SI_layer_potential}
\end{equation}
Here, $U_0$ is the effective potential difference between adjacent graphene layers. This field-dependent tight-binding model was used to calculate the band dispersions, layer-resolved spectral weights, Berry curvature, quantum metric, and the evolution of the gaps $\Delta_1$ and $\Delta_2$ presented in the main text.

\subsection{Hamiltonian and K-point level sequence}
To isolate the origin of the field-driven band reconstruction, we consider the minimal continuum model of R7G containing the intralayer Dirac velocity $v_0$, the nearest-layer dimer hopping $\gamma_1$, and a uniform potential drop $U_0$ between adjacent layers. Remote hoppings and self-consistent screening are omitted because the purpose of the model is to identify the relevant level sequence and hybridization mechanism. In the basis $(A_1,B_1,\ldots,A_7,B_7)$, the Hamiltonian reads
\begin{equation}
H_{\xi}(\mathbf q)=
\begin{pmatrix}
 h_1&T&0&\cdots\\
 T^{\dagger}&h_2&T&\cdots\\
 0&T^{\dagger}&h_3&\cdots\\
 \vdots&\vdots&\vdots&\ddots
\end{pmatrix},
\label{eq:SI_full_H}
\end{equation}
where, taking $U_0>0$ without loss of generality,
\begin{equation}
h_l=
\begin{pmatrix}
 U_l&v_0\pi_{\xi}^{\dagger}\\
 v_0\pi_{\xi}&U_l
\end{pmatrix},
\;
T=
\begin{pmatrix}
0&0\\
\gamma_1&0
\end{pmatrix},
\;
U_l=(l-4)U_0,
\label{eq:SI_blocks}
\end{equation}
$\pi_{\xi}=\xi q_x+i q_y$, and $\xi=\pm1$ distinguishing the K/K' valleys. We define
\begin{equation}
x\equiv\frac{U_0}{\gamma_1},
\;
r\equiv\sqrt{1+\frac{x^2}{4}},
\;
R\equiv\gamma_1 r
      =\sqrt{\gamma_1^2+\frac{U_0^2}{4}}.
\label{eq:SI_x_r}
\end{equation}

At K, where $\mathbf q=0$, the two non-dimer surface orbitals have energies
$\pm3U_0$. The remaining twelve orbitals form six independent dimers with energies
\begin{equation}
    E_l^{\pm}
    =
    U_0\left(l-\frac{7}{2}\right)\pm R,
    \qquad l=1,\ldots,6.
    \label{eq:SI_dimer_ladder}
\end{equation}
The three dimer branches relevant to the positive-energy K-point gap edge can be written,
in units of $\gamma_1$, as
\begin{equation}
    \varepsilon_1=r-\frac{5x}{2},
    \qquad
    \varepsilon_2=r-\frac{3x}{2},
    \qquad
    \varepsilon_3=r-\frac{x}{2}.
\end{equation}
Together with the surface level $3x$, these branches generate five characteristic values:
\begin{align}
&\text{surface-to-first-dimer K-gap-edge switch:}
\nonumber\\[-2pt]
&3x=\varepsilon_1
\quad\Longrightarrow\quad
x_{\mathrm{sd}}=\frac{1}{\sqrt{30}},
\label{eq:SI_xsd}
\\[8pt]
&\text{first K-point gap closing:}
\nonumber\\[-2pt]
&\varepsilon_1=0
\quad\Longrightarrow\quad
x_{c1}=\frac{1}{\sqrt{6}},
\label{eq:SI_xc1}
\\[8pt]
&\text{first-to-second-dimer K-gap-edge switch:}
\nonumber\\[-2pt]
&-\varepsilon_1=\varepsilon_2
\quad\Longrightarrow\quad
x_{K\mathrm{sw}}=\frac{2}{\sqrt{15}},
\label{eq:SI_xKsw}
\\[8pt]
&\text{second K-point gap closing:}
\nonumber\\[-2pt]
&\varepsilon=0
\quad\Longrightarrow\quad
x_{c2}=\frac{1}{\sqrt{2}},
\label{eq:SI_xc2}
\\[8pt]
&\text{switch to the central-dimer gap edge:}
\nonumber\\[-2pt]
&-\varepsilon_2=\varepsilon_3
\quad\Longrightarrow\quad
x_L=\frac{2}{\sqrt{3}}.
\label{eq:SI_xL}
\end{align}
The switch at $x_{\mathrm{Ksw}}$ occurs at a finite gap: it changes the identity of the dimer branch controlling the direct K-point gap and is neither a gap closing nor 
an additional band inversion.
These characteristic values are exact within the symmetric linear-potential,
nearest-neighbor model;
remote hoppings and self-consistent screening generally shift these values quantitatively while preserving the qualitative sequence over the parameter range
considered.

These scales define three model sectors,
\begin{equation}
    \begin{split}
        \text{small-$x$ sector:} &\quad 0<x<x_{\mathrm{sd}},\\
        \text{intermediate-$x$ sector:} &\quad x_{\mathrm{sd}}<x<x_{\mathrm{L}},\\
        \text{large-$x$ sector:} &\quad x>x_{\mathrm L}
    \end{split}
    \label{eq:SI_model_sectors}
\end{equation}

The experimental LP condition lies in the small-$x$ sector, while the
dispersive layer-hybridized condition LH-I and the flat-band layer-hybridized
condition LH-II both lie in the intermediate-$x$ sector.
The large-$x$ sector is not reached experimentally.

Because the spectrum is particle-hole symmetric in the minimal model,
the direct K-point gap $\Delta_1$ is twice the smallest positive K-point energy.
Its complete form is
\begin{equation}
    \dfrac{\Delta_1}{2\gamma_1}
    =
    \begin{cases}
        3x, &0<x<x_{\mathrm{sd}},\\[3pt]
        r-\dfrac{5x}{2}, &x_{sd}<x<x_{c1},\\[7pt]
        \dfrac{5x}{2}-r, &x_{c1}<x<x_{\mathrm{Ksw}},\\[7pt]
        r-\dfrac{3x}{2}, &x_{\mathrm{Ksw}}<x<x_{c2},\\[7pt]
        \dfrac{3x}{2}-r, &x_{c2}<x<x_{\mathrm L},\\[7pt]
        r-\dfrac{x}{2}, &x>x_{\mathrm{L}}.
    \end{cases}
    \label{eq:SI_K_gap_piecewise}
\end{equation}
Equation~\eqref{eq:SI_K_gap_piecewise} gives the two K-point gap closings and the intervening gap-edge switches shown in Fig.~3 of the main text.

\subsection{Flatness diagnostic and quantum geometry}

Denoting the finite-momentum Mexican-hat band edge by $\mathbf q_{\mathrm M}$, with momentum measured relative to K,
we define
\begin{equation}
\Delta_1
=
E_{\mathrm c}(\mathbf 0)
-
E_{\mathrm v}(\mathbf 0),
\qquad
\Delta_2
=
E_{\mathrm c}(\mathbf q_{\mathrm M})
-
E_{\mathrm v}(\mathbf q_{\mathrm M}).
\label{eq:SI_gap_definitions}
\end{equation}
Their difference,
\begin{equation}
\delta_\Delta\equiv\Delta_2-\Delta_1,
\label{eq:SI_flatness_metric}
\end{equation}
provides a practical measure of the low-energy dispersion between these two characteristic momenta. A small $\delta_\Delta$ identifies a flat-band condition. Accordingly, $\delta_\Delta$ is small in LP, becomes large in LH-I, and decreases again in LH-II, capturing the reentrant emergence of the layer-hybridized flat-band manifold.

For an isolated band $n$, the abelian quantum-geometric tensor can be written as
\begin{align}
\mathcal Q_{ij}^{(n)}(\mathbf k)
&=
\sum_{m\neq n}
\frac{
\langle n|\partial_{k_i}H|m\rangle
\langle m|\partial_{k_j}H|n\rangle
}{
(E_n-E_m)^2
},
\qquad\\
g_{ij}^{(n)}
&=
\operatorname{Re}\mathcal Q_{ij}^{(n)},
\qquad
\Omega_{ij}^{(n)}
=
-2\operatorname{Im}\mathcal Q_{ij}^{(n)}.
\label{eq:SI_QGT}
\end{align}
Each avoided crossing reduces the interband energy separation and rapidly changes the multilayer composition of the eigenstates. Successive avoided crossings therefore produce the concentric enhancements of the Berry curvature and quantum metric in LH-II.

\subsection{Analysis of the near-\ef~spectral-weight suppression}
This section describes how we characterize the spectral weight suppression in the intermediate dosing regime. Because the energy scale is comparable to, and in places smaller than 15 meV, the highest achievable energy scale at MAESTRO, the separation between the EDC peak alone cannot firmly establish a well-resolved gap. We therefore examine the feature from several angles. We first verify that it is not an artifact of a drifting Fermi level, then analyze the near \ef~spectra using two complementary treatments — symmetrization and division by the Fermi–Dirac distribution.

To rule out a drifting Fermi level as the origin of the suppression, we use the Bernal-stacked heptalayer graphene region adjacent to the R7G as an internal reference, since the two regions share a common ground and are exposed to the same dosing sequence. As B7G remains gapless under dosing, any shift in its Fermi edge would reflect a shift of \ef~rather than an intrinsic gap. We find no such shift over the dosing range where the suppression appears in R7G (Fig. 2). 

% First, we have characterized any potential \ef~shift during a dosing measurement by benchmarking on the Bernal graphene on each device next to the R7G. As these flakes share the same ground and undergo the same dosing sequence, and that B7G remains gapless in this process, our measurement of the B7G in a dosing sequence shows that the \ef~does not shift during a dosing sequence (Extended Data Figs. 5, Fig. 4g). 

% When we measure R7G in the intermediate dosing regime where the surface valence band comes near \ef, we observe a spectral weight shift away from \ef~in two independent dosing sequences carried out with the highest energy resolution achievable in our nano-ARPES setup (15 meV). Because the characteristic energy scale of this feature is comparable to, and in some cases smaller than, the experimental energy resolution, identifying a well-resolved gap from the EDC peak separation alone is difficult to achieve in the current setup. Here we discuss a few methods that we have used in our efforts to evaluate this feature.
% %We therefore did not rely on a single analysis procedure or define the observed feature solely from the separation between two fitted peaks. 

To reduce the impact of the Fermi cutoff on our analysis, we symmetrize the EDCs about \ef,
\begin{equation}
    I_{\mathrm{sym}}(E)
    =
    I(E)+I(-E),
\end{equation}
which assumes an approximately particle--hole-symmetric spectral function near \ef. We emphasize here that we do not assume that the putative spectral weight suppression is in any way particle-hole symmetric, but only utilize this commonly applied method to analyze our data. In the dosing range where the spectral-weight suppression is observed in the raw spectra, the symmetrized EDCs develop a two-peak line shape with reduced spectral weight at \ef. We therefore treat the symmetrized spectra primarily as a qualitative indication of suppressed spectral weight rather than a fully resolved quasiparticle gap.

As a second approach, we divide the measured EDCs by a Fermi-Dirac distribution convolved with the experimental energy resolution. This reveals the spectral line shape immediately above \ef~without the strong influence of the Fermi cutoff. In the same dosing range, the spectral features revealed in this way are displaced away from \ef, consistent with the suppression observed in the raw and symmetrized spectra. 

%To establish reproducibility, we measured the near-\ef~spectra in two independent fine-dosing sequences under high-energy-resolution conditions. In addition to the data presented in Fig.~\ref{fig2}, Extended Data Fig. 7 shows additional symmetrized and Fermi-Dirac divided EDCs for an independent dosing sequence that passes into and out of the regime where spectral weight suppression occurs. In both data sets, the suppression is confined to
%This measurement hints that the suppressed spectral weight only appears in 
%a finite dosing range in the LH-I regime, coinciding with the surface conduction band  crossing \ef.
%Extended Data Fig. 6f shows the characterization of the energy scale of the suppression
%This reproducibility, together with the consistent behavior observed in the raw, symmetrized, and Fermi-Dirac -divided spectra, supports the assignment of the feature to an intrinsic low-energy spectral response of rhombohedral graphene rather than an artifact of the Fermi cutoff, a particular dosing sequence, or an individual device.
%To characterize the magnitude of the suppression, we use the separation between the spectral features on the two sides of symmetrized \ef~as a characteristic suppression energy scale. Because this energy scale is comparable to the experimental energy resolution, it should not be interpreted as a precisely resolved quasiparticle gap. 
To conclude, within the present experimental energy resolution and spectral linewidth, we cannot resolve the detailed quasiparticle structure inside the suppressed region or uniquely identify its microscopic origin. Higher energy resolution nano-ARPES measurements are needed to resolve this intriguing spectral feature.%e therefore use the characteristic suppression energy scale only as a phenomenological measure of the near-\ef~spectral-weight suppression.

%%%%%%%%%%%%%%%%%%%%%%%%%Extended Data%%%%%%%%%%%%%%%%%%%%%
\clearpage
\newpage
\pagebreak

\onecolumngrid
\makeatletter
\renewcommand{\fnum@figure}{\textbf{Extended Data Fig.~\thefigure}}
\makeatother
\setcounter{figure}{0}
\renewcommand{\thefigure}{\arabic{figure}}

\begin{figure}[htbp]
    \centering
    \includegraphics[width=\textwidth]{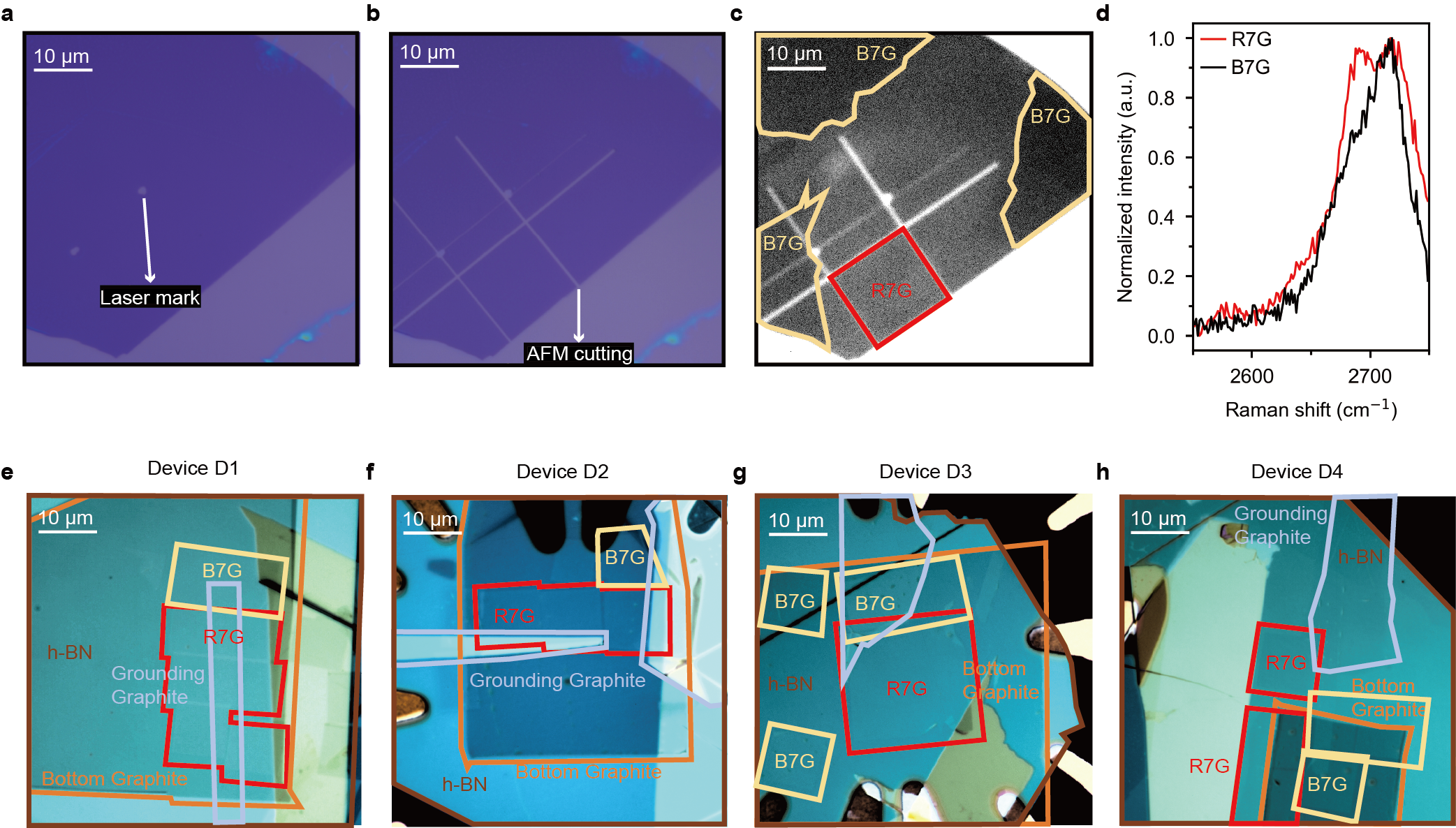}
    \caption{
       \textbf{Identification of R7G and optical images of measured devices.} 
        \textbf{a}--\textbf{b}, Optical image of R7G exfoliated on SiO2/Si substrate before and after AFM etching. \textbf{c}, Infrared image of the same flake after AFM cutting, showing distinct contrast between R7G and B7G. \textbf{d}, Normalized Raman spectra of R7G and B7G measured from respective area.  \textbf{e}--\textbf{h}, Optical images of device D1, D2, D3, and D4, shown from left to right. Red, yellow, orange, cyan, and brown solid outlines indicate R7G, B7G, bottom graphite, grounding graphite, and hBN, respectively.
       }\label{fig:S1devices}
\end{figure}

\clearpage
\begin{figure*}[h]
 \centering
    \includegraphics[width=\textwidth]{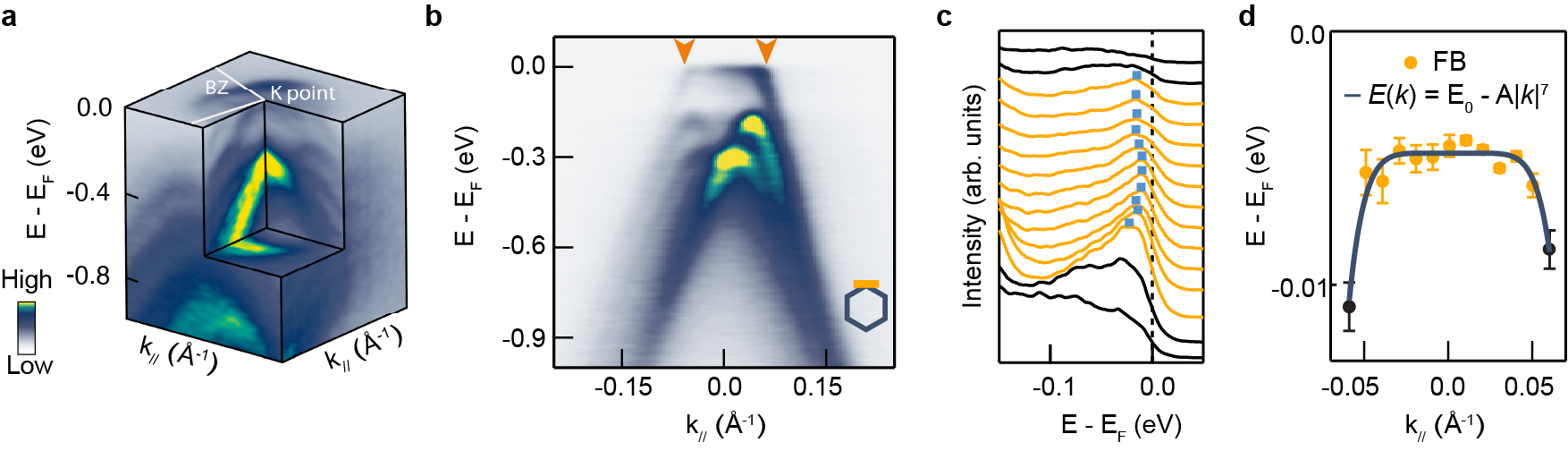}
\caption{
\textbf{Spectroscopic characterization of the pristine flat band.}
\textbf{a}, Three-dimensional illustration of the measured band structures of pristine R7G around the K point. 
    \textbf{b}, Spectral image of pristine R7G along the momentum cut at the K point showing the flat valence-band near the Fermi level. Inset: the
    location of the momentum cut. 
    \textbf{c}, Energy distribution curves (EDCs) extracted from the region marked by the two orange arrows in \textbf{d}. The spectral signatures of the flat band are highlighted by blue markers.
    \textbf{d}, Extracted flat-band peak positions as a function of momentum relative to the K point. Error bars indicate the uncertainty in the extracted peak energies. The solid line shows a fit using $E(k)=E_0-A|k|^7$, with the K point defined as $k=0$.
}
\label{fig:S8}
\end{figure*}

\clearpage
\begin{figure*}[h]
    \centering
    \includegraphics[width=0.5\textwidth]{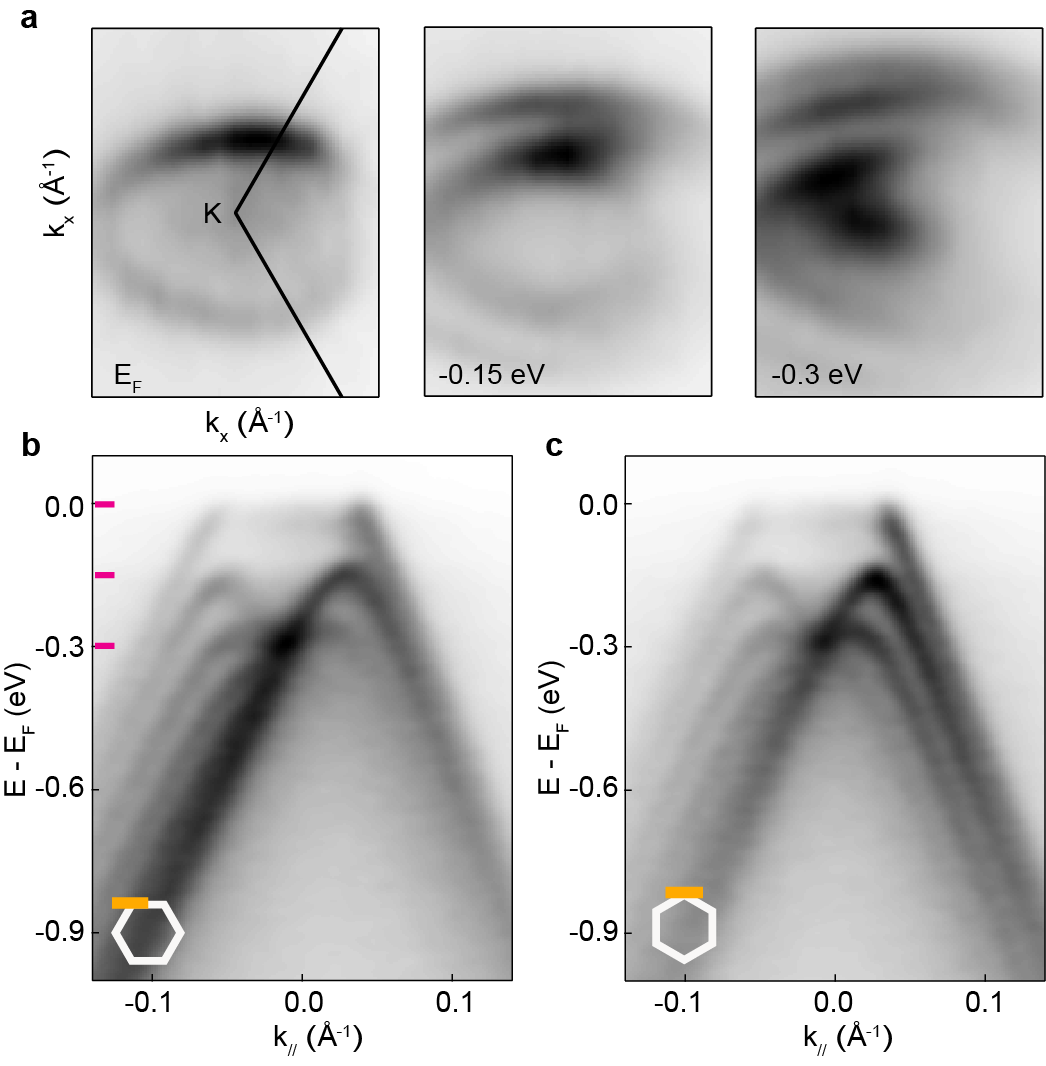}
    \caption{
    \textbf{Electronic structure near the K point in pristine R7G.} 
    \textbf{a}, Constant-energy contours measured around the K point at the Fermi level (\ef), $E-E_{\mathrm{F}}=-0.15$ eV, and $-0.3$ eV. The black lines in the Fermi-surface map indicate the Brillouin-zone (BZ) boundary. 
    \textbf{b}, Band dispersion measured along the K--K$'$ direction, with the energies of the constant energy contours marked by pink bars. 
    \textbf{c}, Band dispersion measured along the direction perpendicular to $\Gamma$--K. No significant difference in the overall band dispersion is observed between the two momentum-cut directions within the experimental resolution.
    }
    \label{fig:S2Kcuts}
\end{figure*}

\clearpage
\begin{figure*}[ht!]
      \centering
      \includegraphics[width=\textwidth]{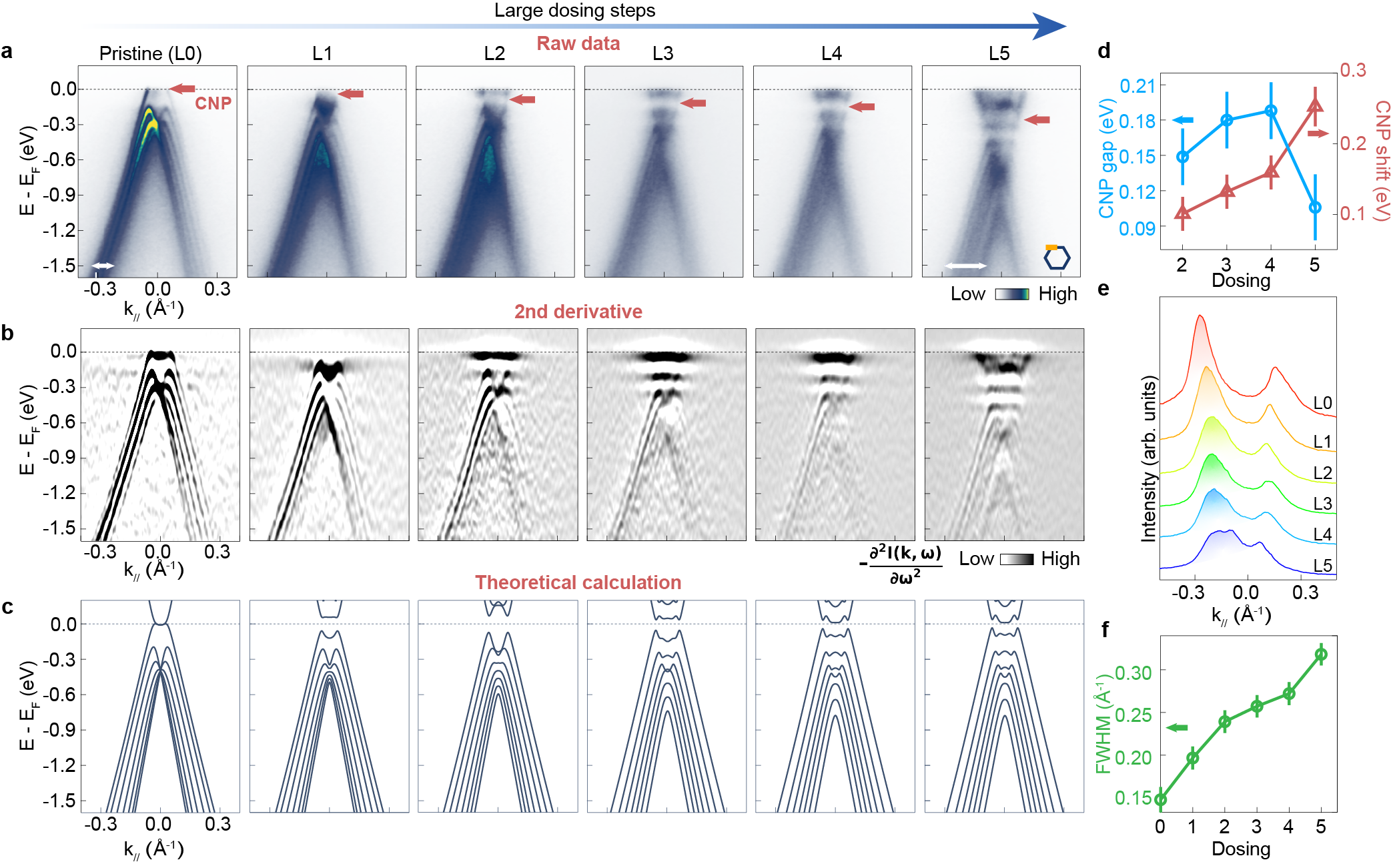}
      \caption{\textbf{Dosing-induced evolution of the electronic band structure.} 
      \textbf{a}, Band dispersions near the K point as a function of coarse dosing step. Red arrows mark the CNP, which shifts down in energy upon dosing (see Methods). White arrows indicate the momentum separation of the dispersive portion of the bands, which increases upon dosing. Inset: The location of the momentum cut.
      \textbf{b}, Second energy derivative spectra of the corresponding data in \textbf{a} for enhanced contrast. 
      \textbf{c}, First-principles calculations of the band structure as a function of the out-of-plane displacement field, shown for the cut perpendicular to $\Gamma$K.
      \textbf{d}, Dosing-induced evolution of the band gap at the CNP (blue markers, left axis) and the shift of the CNP relative to \ef~(red markers, right axis). 
      %See Methods and Extended Data Fig.~3 for details.
      \textbf{e}, Momentum distribution curves (MDCs) extracted at $E$-\ef~= -1.5 eV at each dosing step. The shaded regions highlight increased momentum splitting due to dosing.
      \textbf{f}, Extracted full-width at half maximum (FWHM) (green markers, left axis) of the MDC peak in \textbf{e}.
      }
      \label{figS7}
 \end{figure*}

%\clearpage
%\begin{figure*}[h]
    %\centering
    %\includegraphics[width=0.28\textwidth]{figures/S5CNPgap.png}
    %\caption{
    %\textbf{Raw EDCs and fitting procedure for extracting the CNP gap and CNP shift.} Representative EDCs obtained by integrating the photoemission intensity over a momentum range of $\pm 0.1~\mathrm{\AA^{-1}}$ around the K point under different dosing conditions (L2--L5). The black curves show the fitting results. Vertical bars mark the fitted conduction-band and valence-band peak positions, and their energy separation defines the CNP gap. Red arrows indicate the CNP, defined as the midpoint between the fitted conduction-band and valence-band peak positions. The energy of the CNP with respect to \ef~defines the CNP shift.}
    
    % \color{red}{YX: add a horizontal double-end arrow between the two blue vertical lines to mark the CNP gap.}} 
    %\label{fig:S3CNP}
%\end{figure*}
\clearpage
\begin{figure*}[h]
    \centering
    \includegraphics[width=0.5\textwidth]{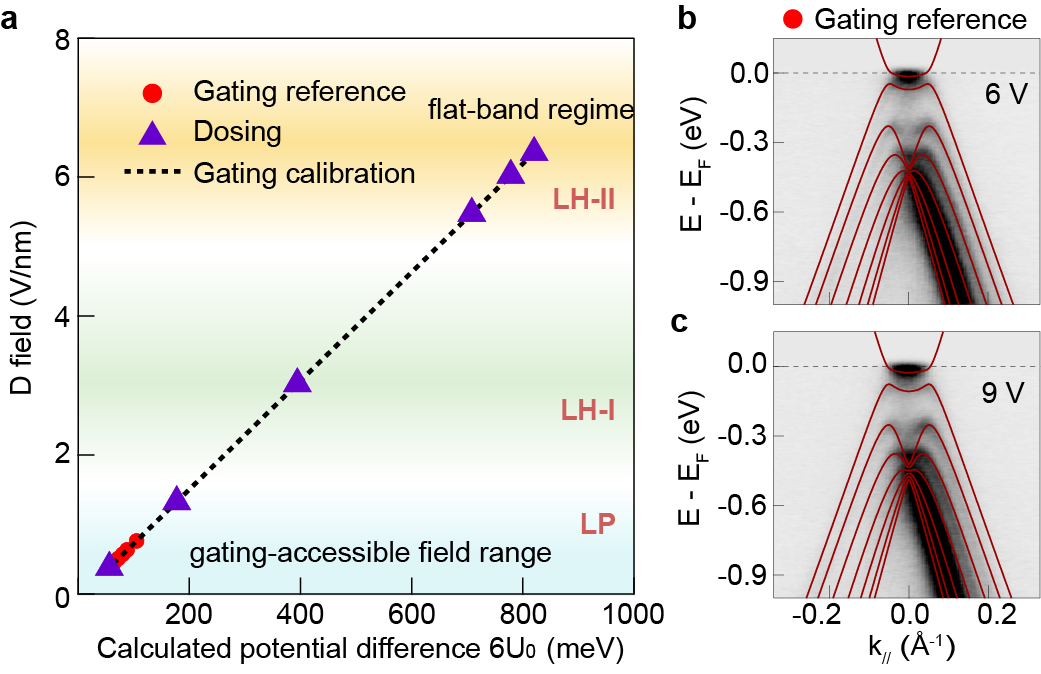}
    \caption{
    \textbf{Calibration of the effective displacement field for the surface-dosing experiment.}
   \textbf{a}, Conversion of the calculated interlayer potential difference $U_0$ to the experimental displacement field. The two red stars denote the reference points obtained from the gating measurements, and the black dashed line shows the extrapolation. Purple triangles indicate the effective displacement fields assigned to different dosing conditions. The blue shaded region denotes the gating-accessible field range. The yellow shaded region denotes the flat-band manifold regime. LP, LH-I, and LH-II label the corresponding electronic regimes with reference to Fig. 3.  \textbf{b}--\textbf{c}, Representative spectra measured on a back-gated device used to determine the two calibration reference points shown in \textbf{a}. The calculated spectra are overlaid in red and rigidly shifted to match the doping.}
    \label{fig:S5Efield_soleil}
\end{figure*}

\clearpage
\begin{figure*}[h]
    \centering
    \includegraphics[width=0.5\textwidth]{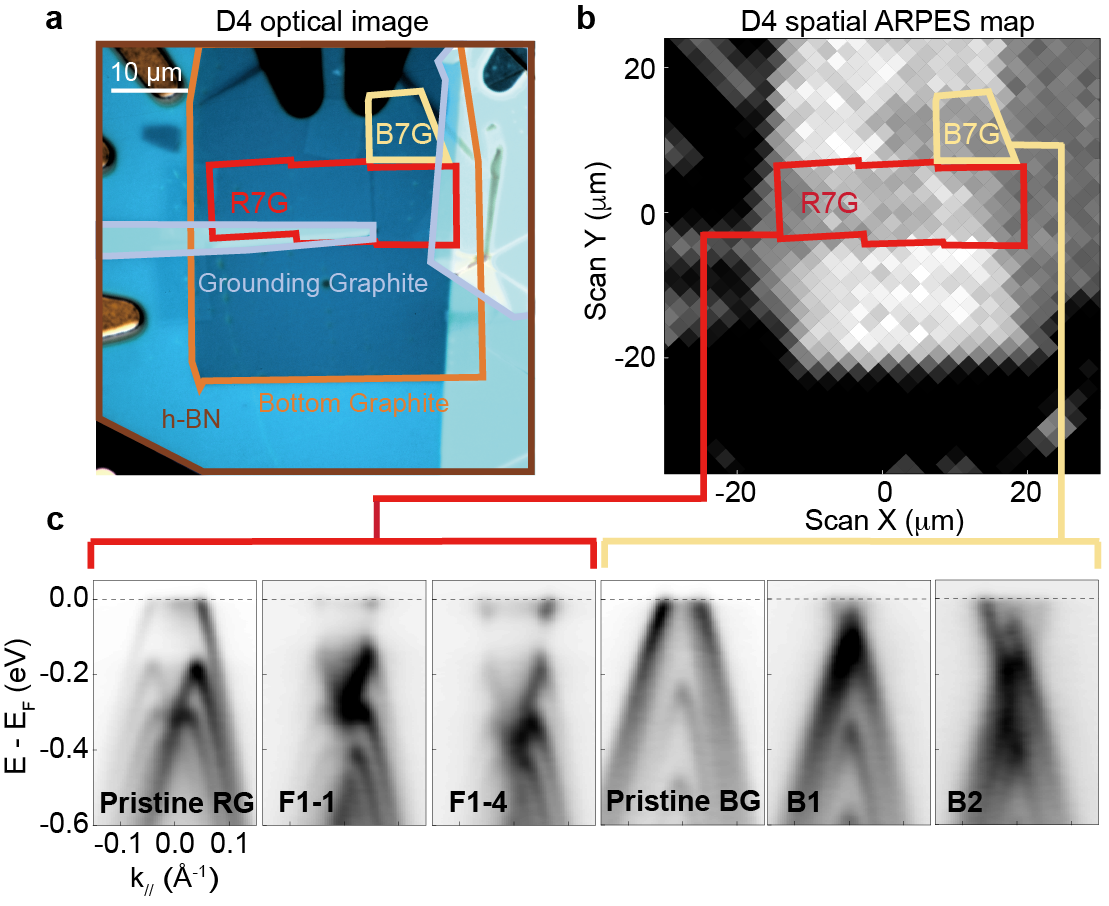}
    \caption{
    \textbf{Spatially resolved ARPES measurements of the R7G and B7G regions.}
    \textbf{a}, Optical image of Device D4.\textbf{b}, Spatial nano-ARPES intensity map of the same device. The R7G and B7G regions are outlined in red and yellow, respectively. \textbf{c}, Representative ARPES spectra acquired from the R7G (red bracket) and B7G (yellow bracket) regions. For R7G, spectra are shown for the pristine state and two representative surface-dosing conditions (F1-1 and F1-4). For B7G, spectra are shown for the pristine state and two representative dosing conditions (B1 and B2).}
    \label{fig:S52DScan}

\end{figure*}

\clearpage
\begin{figure*}
      \centering
      \includegraphics[width=\textwidth]{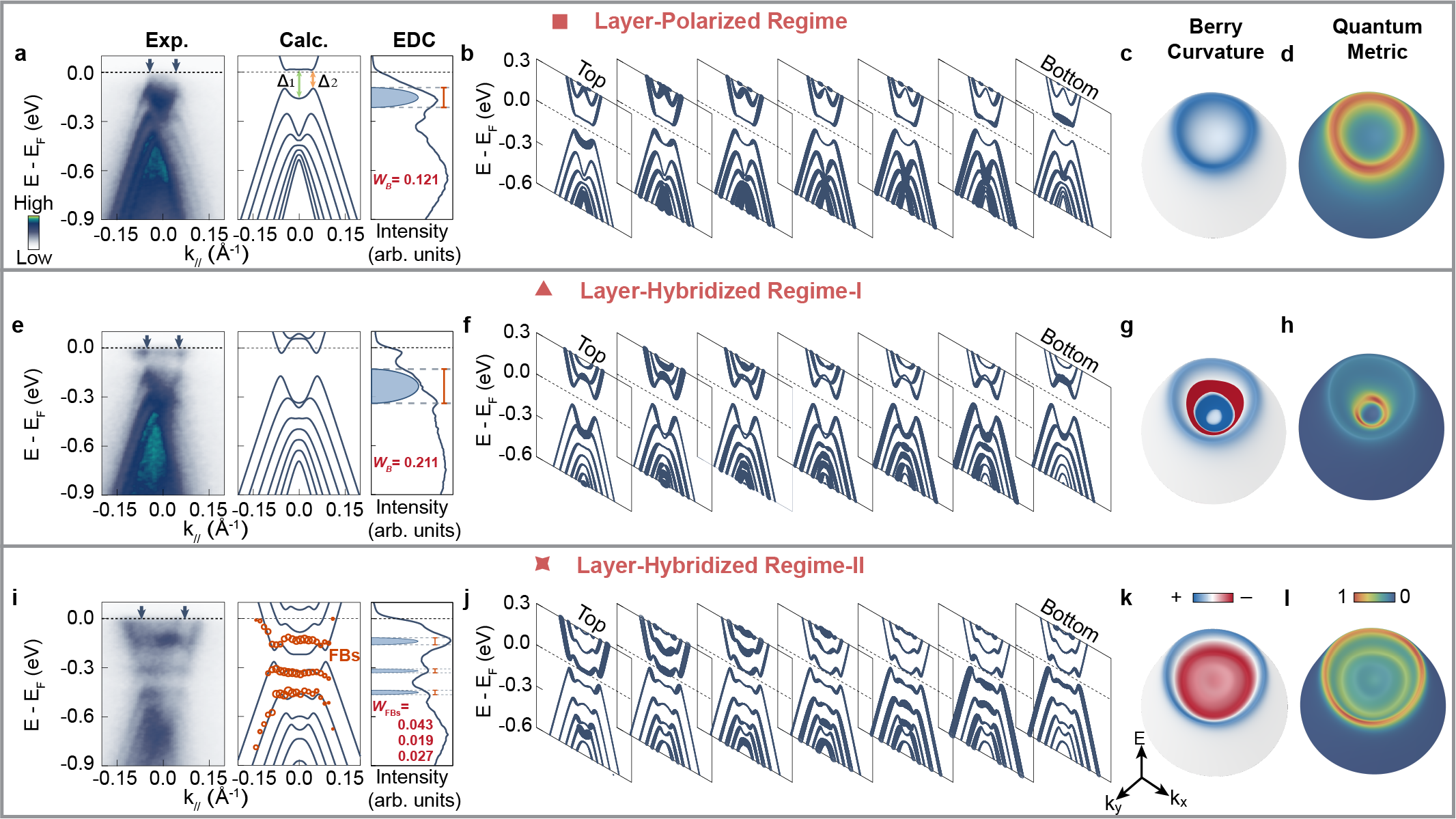}
    \caption{\textbf{Displacement-field-driven flat-band manifold and quantum-geometry ripples.}
   \textbf{a}--\textbf{d}, Measured and calculated dispersions, layer projections, Berry curvature, and quantum metric in the layer-polarized regime (LP). In \textbf{a}, $\Delta_1$ is the direct gap at K and $\Delta_2$ is the gap at the finite-momentum Mexican-hat band edge. The EDC is obtained by integrating the experimental spectral intensity over the momentum range indicated by the blue arrows. The gray dashed lines mark the highest and lowest energies of the band within this range, and the red vertical line indicates the resulting experimental bandwidth, \(W_{\mathrm{B}}=0.121\) eV. In \textbf{b}, the layer-projected spectral weight is plotted for all seven layers from the topmost to the bottommost. In \textbf{c}--\textbf{d}, the topmost valence band is shown in a 3D perspective view, where the Berry curvature or quantum metric is normalized by its maximum absolute value and encoded by the color.
    \textbf{e}--\textbf{h} and \textbf{i}--\textbf{l} show the corresponding results in the first and second layer-hybridized regimes, LH-I and LH-II, respectively. In \textbf{e}, the same analysis yields an experimental bandwidth of $W_{\mathrm{B}}=0.211$~eV. In \textbf{i}, the extracted bandwidths are $W_{\mathrm{FB}}=0.043$, $0.019$, and $0.027$~eV, respectively. LH-I marks the onset of surface--dimer hybridization, whereas LH-II hosts the multiband flat-band manifold. In LH-II, the extracted peak positions of the measured spectra (red circles) are overlaid on the calculated bands, which shows reasonable agreement.
}
      \label{S7regimes.png}
 \end{figure*}

\end{document}